\documentclass[10pt,aps,prl,twocolumn,superscriptaddress,floatfix,longbibliography]{revtex4-2}
\usepackage{amsmath,amssymb,bm}
\usepackage{graphicx}
\usepackage{xcolor}
\definecolor{revisionpurple}{RGB}{128,0,160}
\definecolor{revisionred}{RGB}{200,0,0}
\definecolor{mPink}{HTML}{C46D82}
\definecolor{mGreen}{HTML}{5E8B7E}
\definecolor{mBlue}{HTML}{4A90A4}
\definecolor{mPurple}{HTML}{7A6993}
\usepackage[colorlinks=true,linkcolor=mPink,citecolor=mGreen,urlcolor=mBlue,filecolor=mPurple]{hyperref}

\newcommand{\cC}{\mathcal C}
\newcommand{\cG}{\mathcal G}
\newcommand{\GN}{G_N}
\newcommand{\eps}{\epsilon}
\newcommand{\Vol}{\mathrm{Vol}}

\begin{document}
\title{Topological tomography of entanglement wedges from complexity}
\author{Huiyuan Wang}
\email{huiyuanwang@jxnu.edu.cn}
\affiliation{School of Physics, Jiangxi Normal University, Nanchang 330022, China}
\author{Jiayue Yang}
\email{j43yang@uwaterloo.ca}
\affiliation{Department of Applied Mathematics, University of Waterloo, 200 University Ave W, Waterloo, ON N2L 3G1, Canada}
\affiliation{Institute for Quantum Computing, University of Waterloo, 200 University Ave W, Waterloo, ON N2L 3G1, Canada}
\affiliation{Perimeter Institute for Theoretical Physics, 31 Caroline St N, Waterloo, ON N2L 2Y5, Canada}
\affiliation{Department of Physics and Astronomy, University of Waterloo, 200 University Ave W, Waterloo, ON N2L 3G1, Canada}
\author{Liyun Hu}
\email{hlyun@jxnu.edu.cn}
\affiliation{School of Physics, Jiangxi Normal University, Nanchang 330022, China}
\author{Ru-Min Wang}
\email{ruminwang@sina.com}
\affiliation{School of Physics, Jiangxi Normal University, Nanchang 330022, China}
\author{Robert B. Mann}
\email{rbmann@uwaterloo.ca}
\affiliation{Department of Physics and Astronomy, University of Waterloo, 200 University Ave W, Waterloo, ON N2L 3G1, Canada}
\affiliation{Perimeter Institute for Theoretical Physics, 31 Caroline St N, Waterloo, ON N2L 2Y5, Canada}
\affiliation{Institute for Quantum Computing, University of Waterloo, 200 University Ave W, Waterloo, ON N2L 3G1, Canada}
\affiliation{Department of Applied Mathematics, University of Waterloo, 200 University Ave W, Waterloo, ON N2L 3G1, Canada}
\author{Ming Zhang}
\email[Contact author: ]{mingchang@outlook.com}
\affiliation{School of Physics, Jiangxi Normal University, Nanchang 330022, China}
\begin{abstract}
In three-dimensional anti-de Sitter gravity, subregion complexity is topological, yet a single value cannot tell which boundary intervals share an entanglement wedge component, whether they join pairwise or only collectively, or whether a component wraps a black hole horizon. We prove that the renormalized complexities of all subsets of intervals determine this topology for generic classical static wedges, and that no truncation at fixed subset size suffices. Complexity thus probes emergent spacetime topology and shows that holographic encoding of the bulk can be irreducibly multipartite.
\end{abstract}
\maketitle
\raggedbottom

Holography links boundary entanglement to bulk geometry \cite{Ryu:2006bv,Ryu:2006ef,VanRaamsdonk:2010pw,Takayanagi:2025ula}. The bulk region dual to a boundary subsystem, its entanglement wedge \cite{Czech:2012bh,Wall:2012uf,Headrick:2014cta}, is the region whose physics that subsystem can reconstruct \cite{Dong:2016eik}. For several disjoint regions, the topology of this wedge is physical. Two regions with a connected wedge share a mutual information of order the central charge $c$ \cite{Hubeny:2007re,Headrick:2010zt,Hayden:2011ag,Hartman:2013mia,Faulkner:2013yia}, and a connected wedge is necessary for bulk scattering processes without a local boundary counterpart \cite{May:2019odp,Zhao:2025rnm}. Connectivity can also be collective as several regions may share a connected wedge although no pair does \cite{Balasubramanian:2014hda,Ju:2025tgg,Bao:2026vsl,Ju:2026lst}, so that the bulk region joining them can be reconstructed from the entire collection but from no pair \cite{Almheiri:2014lwa}. In a thermal state, a wedge can moreover wrap the black hole horizon \cite{Hubeny:2013gta,Abt:2017pmf}. The phase structure of the wedge for several intervals is well studied \cite{Ben-Ami:2014gsa}, and multipartite holographic entropies obey the monogamy of mutual information \cite{Hayden:2011ag}, the ineqalitites holographic entropy cone \cite{Bao:2015bfa}, and bounds on multipartite information \cite{Ju:2024hba,Ju:2024kuc,Ju:2025tgg}. For generic configurations the $n$-partite information is nonzero exactly when the joint wedge of the $n$ regions is connected \cite{Hernandez-Cuenca:2023iqh}. Understanding how bulk connectivity is encoded in boundary observables is therefore crucial to understanding how spacetime emerges from quantum information.

Holographic complexity was introduced to describe the growth of black hole interiors, which entanglement alone does not capture \cite{Susskind:2014rva,Stanford:2014jda,Susskind:2014moa,Brown:2015bva,Brown:2015lvg,Belin:2021bga,Jorstad:2022mls,Aguilar-Gutierrez:2023ccv,Baiguera:2025dkc}. In the volume proposal, holographic subregion complexity is proportional to the bulk volume enclosed by a boundary subsystem and its Ryu--Takayanagi (RT) surface \cite{Alishahiha:2015rta,Ben-Ami:2016qex}. In three bulk dimensions, the renormalized volume is topological. Abt et al.\ showed that on constant-curvature static slices the Gauss-Bonnet theorem reduces renormalized subregion complexity to the Euler characteristic of the wedge plus a term determined by the number of intervals \cite{Abt:2017pmf}. Entanglement entropies encode the same RT phases \cite{Abt:2018ywl} but vary continuously with the endpoints, while the finite complexity is quantized in units set by $c$ and jumps only when the topology changes. Quantized complexity gaps and sign-indefinite tripartite combinations \cite{Caputa:2026ldd}, the entanglement wedge polygon \cite{Fujiki:2026ucr}, and the complexity dynamics of disjoint subsystems \cite{Fan:2025moc,Fan:2026yhs,Haah:2025hyf} have recently been studied.

The topological nature of subregion complexity poses a fundamental question: how much information about the emergence of bulk connectivity remains after the loss of detailed geometric information? In the vacuum the Euler characteristic counts the components of the wedge and does not identify the intervals in each component. In a black hole exterior even the count is ambiguous, since an annular component reduces the Euler characteristic, such that one connected disk has the same complexity as an annulus beside a separate disk. Can subregion complexity nonetheless reveal which boundary subsystems must be combined to reconstruct a connected bulk region? Can such reconstruction require arbitrarily many subsystems? In this paper we prove that the renormalized volume complexities of all labeled subsets of boundary intervals fully determine the topology of their entanglement wedges for any number of disjoint intervals in classical vacuum three-dimensional anti-de Sitter (AdS$_3$) spacetime and in the exterior of a static, nonrotating Ba\~nados-Teitelboim-Zanelli (BTZ) black hole \cite{Banados:1992wn,Banados:1992gq}, away from degenerate RT phases. Remarkably, even in the vacuum, arbitrarily many boundary intervals can share a connected entanglement wedge, yet no proper subset connects even two of them. Hence, subregion complexities up to any fixed order are insufficient to reconstruct bulk connectivity in general.

\begin{figure}[!t]
 \includegraphics[width=\columnwidth]{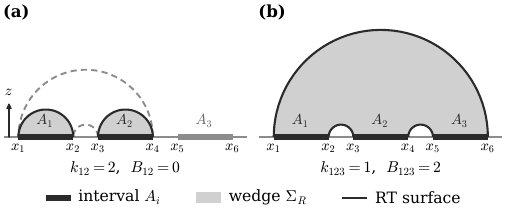}
 \caption{Setup of \eqref{eq:setup} for three equal intervals with gaps $s=0.45\,\ell$, within the window $r_2<r<r_3$ of \eqref{eq:threshold}, drawn to scale. Solid arcs are the minimal RT candidate and shading is the homology region $\Sigma_R$. (a) For the pair $R=\{1,2\}$ the disconnected matching is minimal, the connected one (dashed) is longer, and $\Sigma_{12}$ is two disks. (b) For $R=\{1,2,3\}$ the single shell is minimal and $\Sigma_{123}$ is one disk, though no pair is connected.}
 \label{fig:setup}
\end{figure}

\textcolor{mGreen}{\textit{Geometric observable.}}---The metric for the static slice of vacuum AdS$_3$ and the union of $n$ disjoint intervals on its conformal boundary are
\begin{equation}
 \begin{aligned}
 ds^2=\frac{L^2}{z^2}(dz^2+dx^2),\, A=\bigcup_{i=1}^{n} A_i,\,
 A_i=[x_{2i-1},x_{2i}],
 \end{aligned}
 \label{eq:setup}
\end{equation}
where $L$ is the curvature radius, $x_1<\cdots<x_{2n}$, and $i$ labels the interval. For a nonempty subset $R\subseteq[n]$ with $[n]=\{1,\ldots,n\}$, write $A_R=\bigcup_{i\in R}A_i$. Throughout, $R$ denotes a fixed target subset, and $U\subseteq R$, with $U=R$ permitted, denotes a subset over which we sum or search. A candidate $P$ is a noncrossing perfect matching of the $2|R|$ endpoints, and its RT score
\begin{equation}
 \mathfrak s_P=\sum_{(p,q)\in P}\log\frac{x_{q}-x_{p}}{\ell_0}
 \label{eq:score}
\end{equation}
is the total length of its arcs in units of $2L$, up to a cutoff-dependent but candidate-independent constant \cite{Ryu:2006bv,Headrick:2010zt}, where $p<q$ labels paired endpoints and $\ell_0$ is an arbitrary reference length. Each candidate has $|R|$ arcs, and $\ell_0$ enters every score through the same additive constant $-|R|\log\ell_0$, not altering phase selection. The minimum defines the wedge homology region $\Sigma_R$, shown in Fig. \ref{fig:setup} for three intervals. We initially stay away from phase boundaries, where distinct candidates tie, and return to them below.

We define $\cC_R=\Vol(\Sigma_R)/(8\pi L\GN)$ with $\GN$ denoting Newton's constant \cite{Alishahiha:2015rta,Ben-Ami:2016qex}, and subtract the divergence, which is proportional to the total length of $A_R$ \cite{Carmi:2016wjl}, to obtain the renormalized complexity $\cC_{R,\mathrm{ren}}$. Let $\chi_R$ be the Euler characteristic of $\Sigma_R$ and $k_R$ its component number. The Gauss-Bonnet theorem, with geodesic RT boundaries and cutoff corner angles approaching $\pi/2$, yields \cite{Abt:2017pmf}
\begin{equation}
 \cC_{R,\mathrm{ren}}=\frac{c}{12}(|R|-2\chi_R)
 =\frac{c}{6}B_R-\frac{c}{12}|R|,
 \label{eq:master}
\end{equation}
where $c=3L/(2\GN)$ \cite{Brown:1986nw}, and the bridge number $B_R=|R|-k_R$ counts independent connections among the intervals (see Fig. \ref{fig:setup} for example). The second equality relies on the vacuum property that each component is a disk, so that $\chi_R=k_R$. A component containing $m$ intervals contributes $m-1$ to $B_R$. See the End Matter for details.

The renormalized complexity still includes contributions that belong to the intervals individually, such as the term in \eqref{eq:master} fixed by the number of intervals. Each vacuum singleton has $\cC_{\{i\},\mathrm{ren}}=-c/12$, so
to isolate the part due to connections among the intervals, we subtract the complexities of the same intervals taken individually, obtaining the calibrated complexity as
\begin{equation}
 \widehat\cC_R=\cC_{R,\mathrm{ren}}
 -\sum_{i\in R}\cC_{\{i\},\mathrm{ren}}
 =\frac{c}{6}B_R.
 \label{eq:calib}
\end{equation}
Any finite counterterm localized at the endpoints would be the same for an interval on its own and in a union, so it would cancel as well. The calibrated complexity is the $|R|$-partite complexity gap of  \cite{Caputa:2026ldd} and, for two intervals, minus the mutual complexity \cite{Alishahiha:2018lfv,Caceres:2019pgf,Auzzi:2019vyh}. Its nonnegativity, evident in \eqref{eq:calib}, is a superadditivity property of volume complexity \cite{Agon:2018zso,Caputa:2026ldd}.

For a label subset $R$ with $|R|\ge2$, we also define the correlator, an alternating sum of calibrated (or, equivalently,  renormalized) complexities analogous to the multipartite information \cite{Hayden:2011ag,Alishahiha:2014jxa,Caputa:2026ldd}, and its dimensionless vacuum value by
\begin{equation}
 \Delta\cC_{R}=\sum_{\emptyset\ne U\subseteq R}
 (-1)^{|R|-|U|}\widehat\cC_U,
 \;b_{R}=\frac{6}{c}\Delta\cC_{R}\in\mathbb Z.
 \label{eq:corr}
\end{equation}
Because $b_R$ is an integer, correlators are quantized in units of $c/6$. For $|R|=3$, $\Delta\cC_R$ is the
tripartite complexity $M_3$ of Ref.~\cite{Caputa:2026ldd}. Within a chamber, which is a region of endpoint configurations where the RT phase of every subset stays the same, the correlators are constant.

\textcolor{mGreen}{\textit{Pair and collective connectivity.}}---The bridge number counts independent connections among the intervals of $R$. To determine which intervals are joined, we use the partition $\Pi_R$ of the labels in $R$ into the components of $\Sigma_R$, with $k_R=|\Pi_R|$. Two properties of entanglement wedges govern these partitions. One is nesting, a fact that the wedge of a subsystem lies inside the wedge of any larger subsystem \cite{Wall:2012uf,Czech:2023xed}, implies that enlarging a subset can merge components but cannot split them. The other is minimality of the RT surface \cite{Headrick:2007km,Headrick:2013zda}, which implies that each component of $\Sigma_R$, disk or annulus, is itself the wedge of the intervals it contains (End Matter). Together they later enable the partitions to be recovered from the component numbers of the subsets.

Define the pair graph $G$ on $[n]$ by an edge $ij$ precisely when $\Sigma_{\{i,j\}}$ is connected. Realizable patterns of such pair connections were studied in  \cite{Hubeny:2018ijt,Hernandez-Cuenca:2019jpv,Hernandez-Cuenca:2022pst}. For the induced graph $G[R]$, let $k(G[R])$ count its components, including isolated vertices, and let $t_R=|R|-k(G[R])$ be its rank. By nesting, every component of $G[R]$ lies within a single component of $\Sigma_R$, so
\begin{equation}
 B_R=t_R+\cG_R,\quad
 \cG_R=k(G[R])-k_R\ge0.
 \label{eq:split}
\end{equation}
We call $\cG_R$ the number of collective mergers, those needed beyond pair connections. It is positive when the wedge connects distinct components of the pair graph, and vanishes on singletons and pairs.

Substituting \eqref{eq:split} into \eqref{eq:corr} decomposes every correlator as $b_R=b_R^{\mathrm{graph}}+\beta_R$, where $b_R^{\mathrm{graph}}$ is the alternating sum of the ranks $t_U$ over the nonempty subsets $U\subseteq R$ and $\beta_R$ is the same sum of the collective mergers,
\begin{equation}
 \beta_{R}=\sum_{\emptyset\ne U\subseteq R}
 (-1)^{|R|-|U|}\cG_{U},\quad
 \cG_{R}=\sum_{\emptyset\ne U\subseteq R}\beta_{U}.
 \label{eq:inversion}
\end{equation}
The second equality is M\"obius inversion, so these M\"obius coefficients preserve the information from all subset orders.

The graph part can be summed in closed form. For $R=[n]$,
\begin{equation}
 b_n^{\mathrm{graph}}
 =-\!\!\sum_{\substack{S\subseteq[n],\ G[S]\ \mathrm{connected}\\N_G[S]=[n]}}
 (-1)^{n-|S|},
 \label{eq:graphterm}
\end{equation}
where $N_G[S]$ is $S$ together with its adjacent vertices, so that the sum runs over the connected dominating sets $S$ of $G$, and the same expression for $G[R]$ gives $b_R^{\mathrm{graph}}$. For connected $G$ this identity was proved in \cite{Caputi:2023cdp}, and the End Matter provides a short resummation that covers every pair graph. Because the graph part depends only on the pair graph, it can be calculated from the pair complexities and subtracted from every correlator. The subtraction eliminates every contribution of pairwise connections, including the cycles of $G$ that inclusion-exclusion would otherwise overcount, and leaves $\beta_R$.

Two examples isolate the two parts. For three intervals with all pairs connected, nesting connects the triple, so $B_{[3]}=2$ and $b_3=-1$. Since \eqref{eq:graphterm} gives $b_3^{\mathrm{graph}}=-1$ as well, $\beta_{[3]}=\cG_{[3]}=0$, and this negative tripartite correlator contains no information beyond pairs. The graph term of three intervals is $-1$ for a triangle and zero for every other pair graph, and $\cG_{[3]}>0$ requires a disconnected pair graph, so the sign of $b_3$ in the vacuum distinguishes redundant pair connections from a collective merger.

Conversely, add a sufficiently distant fourth interval to a configuration whose triple is connected and whose pairs are disconnected. Then $\cG_{[4]}=\cG_{[3]}=2$ and $\cG$ vanishes elsewhere, so $\beta_{[3]}=2$ but $\beta_{[4]}=0$. The family records the existing triple connection without attributing a new contribution to the fourth interval. Thus, although $\cG_R\ge0$, the coefficients are signed, and a vanishing highest-order coefficient need not imply an absence of connections beyond pairs. Since the pair graph here is empty, the pair complexities alone cannot reveal collective mergers.

\begin{figure}[!t]
 \includegraphics[width=0.8\columnwidth]{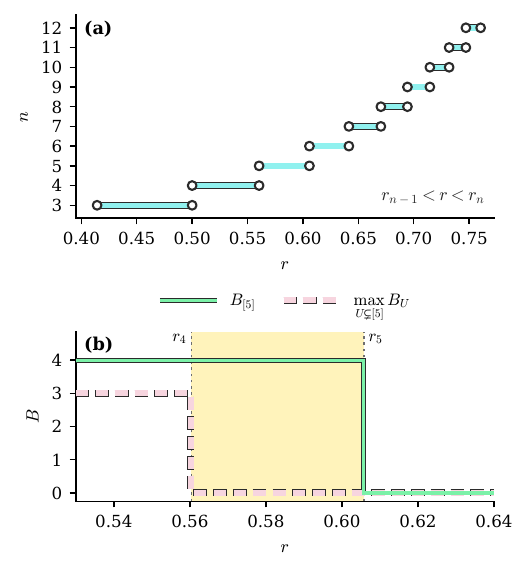}
 \caption{Connectivity supported only at the full subset. (a) Open separation windows $r_{n-1}<r<r_n$ for $n$ equal intervals. (b) Exact enumeration of all noncrossing RT candidates for all 31 nonempty subsets of five equal intervals. The bridge number $B_{[5]}$ of the full set (solid green) is compared with the maximum bridge number of a proper subset (dashed pink). On the shaded window $r_4<r<r_5$ only the full wedge connects, so the only nonzero M\"obius coefficient is $\beta_{[5]}=4$. Both curves are limits from open phases. The threshold points themselves have degenerate RT surfaces.}
 \label{fig:windows}
\end{figure}

\textcolor{mGreen}{\textit{Topology at every order.}}---No inverse can stop at a fixed subset size, because collective mergers can first arise at arbitrarily high order. For $n$ intervals of length $\ell=\ell_0$ separated by equal gaps $s=r\ell$ with $r$ the dimensionless ratio, every fully disconnected candidate has exponentiated score one in \eqref{eq:score}, and that of a shell connecting $m$ consecutive intervals is
\begin{equation}
 f_{m}(r)=[m+(m-1)r]r^{m-1},\quad f_{m}(r_{m})=1,
 \label{eq:threshold}
\end{equation}
which defines increasing thresholds $r_2=\sqrt2-1<r_3=1/2<\cdots$. For every $n\ge3$, on the open window $r_{n-1}<r<r_n$ every proper subset wedge is fully disconnected while the full wedge is connected, as in Fig. \ref{fig:setup} for $n=3$, so the pair graph is empty and
\begin{equation}
 \beta_R=(n-1)\delta_{R,[n]},\quad
 \Delta\cC_n=\frac{c}{6}(n-1).
 \label{eq:windowvalue}
\end{equation}
The RT score factorizes over the blocks of the wedge partition, and on the window only the single shell of the full set lowers it below one (End Matter). Fig. \ref{fig:windows} checks every subset for five intervals.

Configurations within the window and at large separation thus agree on every proper subset but differ in full-wedge connectivity, so no truncation in subset order suffices and every pair mutual information vanishes at order $c$. Such configurations, called holographic exclusive global multipartite entanglement configurations in  \cite{Ju:2025tgg}, arise in holographic quantum secret sharing \cite{Bao:2026vsl} and AdS$_3$-Vaidya dynamics \cite{Ju:2026lst}, where the window was identified numerically for $n\le6$. Extending the full-union analysis of  \cite{Ben-Ami:2014gsa}, the static proof covers every $n$ and every subset and shows that the M\"obius coefficients concentrate at the top order.

\textcolor{mGreen}{\textit{Horizon topology.}}---A black hole changes the relation between the component number $k_R$ and the Euler characteristic $\chi_R$. Consider the thermal state on a boundary circle of radius $R_\partial$, with angular coordinate $\phi\sim\phi+2\pi$. A static slice of the nonrotating BTZ exterior has the metric
$
 ds^2=L^2\left[d\rho^2/\left(\rho^2-h^2\right)+\rho^2d\phi^2\right],
$
where $\rho$ is the dimensionless radial coordinate and $h=r_+/L=2\pi R_\partial T_b$ is the horizon radius $r_+$ in units of $L$ at boundary temperature $T_b$. Equivalently $h=T_b/T_{\rm HP}$ with $T_{\rm HP}=1/(2\pi R_\partial)$. Every wedge component is either a disk or an annulus, and at most one is annular (End Matter). Let the horizon flag $w_R$ be one if a component of $\Sigma_R$ is an annulus, which then winds around the horizon, and zero otherwise. Since an annulus has zero Euler characteristic, $\chi_R=k_R-w_R$, and the Gauss-Bonnet theorem now yields
\begin{equation}
 \cC_{R,\rm ren}=\frac c6(B_R+w_R)-\frac c{12}|R|.
 \label{eq:btzmaster}
\end{equation}
Its finite term is independent of the temperature within a chamber. A connected annulus has the same $B_R$ as a connected disk but $c/6$ more complexity, so connectivity alone cannot distinguish the two.

Since singleton wedges can now be annular, calibration may remove the horizon contribution. Let the calibrated horizon flag $\widehat w_R$ be the part that remains, so that
\begin{equation}
 \widehat\cC_R=\frac c6(B_R+\widehat w_R),\quad
 \widehat w_R=w_R-\sum_{i\in R}w_{\{i\}}.
 \label{eq:btzcalib}
\end{equation}
For the singletons only two cases occur (End Matter). If some interval $A_i$ has an annular wedge, its complementary interval has a disk wedge and nesting gives $w_R=\mathbf1[i\in R]$, where $\mathbf1[\cdot]$ equals one if the condition in brackets holds and zero otherwise. Calibration then removes the entire horizon contribution. Otherwise all singleton wedges are disks and $\widehat w_R=w_R$. In either case $\widehat w_R\in\{0,1\}$. Since nesting still gives $B_R=t_R+\cG_R$ with $\cG_R\ge0$, the correlator of every subset with $|R|\ge2$ resolves three contributions,
\begin{equation}
 \frac6c\Delta\cC_{R}=b_{R}^{\rm graph}+\beta_{R}+\eta_{R},\quad
 \eta_{R}=\sum_{\emptyset\ne U\subseteq R}
                  (-1)^{|R|-|U|}\widehat w_{U},
 \label{eq:horizonmoebius}
\end{equation}
where $\beta_{R}$ is computed in the thermal geometry and $\eta_{R}$ records horizon topology.

\begin{figure}[!t]
 \includegraphics[width=\columnwidth]{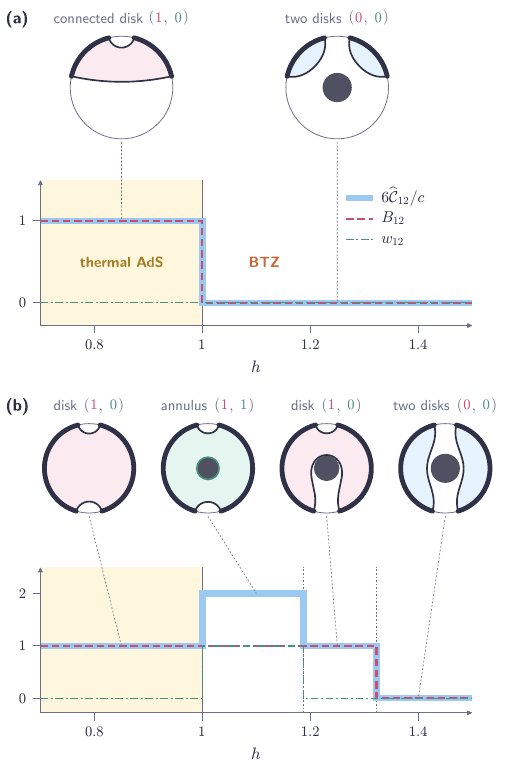}
 \caption{Distinct sources of complexity jumps for two equal angular intervals $A_1=[0,a]$ and $A_2=[a+g,2a+g]$ on the thermal circle, with $g=0.5$.  Above each plateau the wedge $\Sigma_{12}$ is drawn to scale in conformal coordinates at the temperature indicated by its leader, labeled by $(B_{12},w_{12})$. Thin curve represents the RT surface, and the dark disk the black hole, ringed in green where the horizon belongs to the RT surface. (a) $a=1.1$, where the pair disconnects at $h=1$, $(1,0)\to(0,0)$. (b) $a=2.6$, where the connected pair wraps the horizon at $h=1$, $(1,0)\to(1,1)$, and inside BTZ the horizon detaches at $h\simeq1.19$ and the pair disconnects at $h\simeq1.32$ (dotted lines). Lines connecting jumps indicate one-sided limits.}
 \label{fig:btz}
\end{figure}

Two configurations of two equal intervals on the thermal circle, with small intervals in Fig. \ref{fig:btz}(a) and large ones in Fig. \ref{fig:btz}(b), show why separating the contributions in \eqref{eq:horizonmoebius} matters. In the canonical ensemble the dominant bulk saddle changes at the Hawking-Page temperature $T_{\rm HP}$ from thermal AdS to the BTZ black hole \cite{Hawking:1982dh,Witten:1998zw,Maldacena:1998bw}, a first-order transition that is the holographic analog of deconfinement \cite{Witten:1998zw}. Below $T_{\rm HP}$ the spatial geometry is the vacuum disk, above it the black hole, and the RT surfaces of the pair reorganize across the transition (End Matter).

For two parties $\cG_{12}=0$, so a jump of $\widehat\cC_{12}$ results from a change in component number or in the horizon flag, and Fig. \ref{fig:btz} shows both. At the Hawking-Page transition the two configurations jump in opposite directions. Both directions arise because the black hole saddle lengthens geodesics, relative to thermal AdS, by an amount that increases with their angular span $\theta$ (End Matter). The black hole thus breaks the connection between small intervals, which requires the longest geodesic, whereas for intervals that almost fill the circle the horizon joins the minimal boundary, as on an entanglement plateau \cite{Hubeny:2013gta}. Inside the black hole phase, higher temperatures penalize boundaries that cover a gap twice, as the annulus does for both gaps and the connected disk for one, so the horizon is shed before the connection. Though the RT competition and the size of each jump are known \cite{Ben-Ami:2014gsa,Abt:2017pmf}, our approach identifies the distinct topological origins of these complexity jumps.

\textcolor{mGreen}{\textit{Topological tomography.}}---The calibrated complexities of all labeled subsets fix every partition $\Pi_R$ and every calibrated horizon flag $\widehat w_R$. With $\widehat w_R=0$ in the vacuum, \eqref{eq:btzcalib} covers both geometries. For every nonempty subset $U\subseteq R$,
\begin{equation}
 \frac6c\widehat\cC_{U}=|U|-k_{U}+\widehat w_{U}\le |U|.
 \label{eq:discrete_bound}
\end{equation}
Since $k_{U}\ge1$ and $\widehat w_{U}\le1$, equality requires a connected wedge whose horizon contribution survives calibration. The inverse therefore first identifies the subsets that saturate this bound. The complete calibrated family gives
\begin{equation}
 \begin{aligned}
 \widehat w_R&=\max_{\emptyset\ne U\subseteq R}
       \mathbf1\!\left[\frac6c\widehat\cC_{U}=|U|\right],\\
 B_R&=\frac6c\widehat\cC_R-\widehat w_R,\quad k_R=|R|-B_R.
 \end{aligned}
 \label{eq:tomography}
\end{equation}
When singleton wedges are disks, a saturating subset is a connected annulus, and by component minimality every annular component of $\Sigma_R$ is itself such a subset. Nesting carries its horizon cycle to every larger wedge. When a singleton is annular, $6\widehat\cC_{U}/c=B_{U}<|U|$ for every $U$, so no subset saturates and \eqref{eq:tomography}  yields $\widehat w_R=0$. In either case the maximal connected subsets recover the partitions,
\begin{equation}
 \Pi_R=\{\text{maximal }U\subseteq R\text{ with }k_{U}=1\}.
 \label{eq:complete}
\end{equation}
The End Matter provides the common argument.

A three-interval example now shows the inverse at work. At $h=1.1$, configuration I has the angular intervals $[0,0.2]$, $[0.29,0.49]$, $[0.58,0.78]$ and configuration II has $[0,2.6]$, $[3.1,5.7]$, $[5.98,6.00]$, in radians and in label order. All singleton wedges are disks, and their calibrated complexities vanish by definition. Comparing the RT candidates gives
\begin{equation}
 \frac6c(\widehat\cC_{12},\widehat\cC_{13},
           \widehat\cC_{23},\widehat\cC_{123})=\begin{cases}
 (0,0,0,2),&\text{I},\\
 (2,0,0,2),&\text{II}.
 \end{cases}
 \label{eq:inverse_example}
\end{equation}
The full complexity is identical, $\widehat\cC_{123}=c/3$, but the subset complexities separate its geometric sources. In I no subset saturates the bound in \eqref{eq:discrete_bound}, so $\widehat w_{123}=0$ and $B_{123}=2$. The triple forms one connected disk, $\Pi_{123}=\{\{1,2,3\}\}$, although no pair is connected. In II the pair $12$ saturates, so $\widehat w_{123}=1$ and $B_{123}=1$. Since $12$ is the only connected pair, $\Pi_{123}=\{\{1,2\},\{3\}\}$.

The calibrated complexities of all nonempty labeled subsets determine the partitions and calibrated horizon flags via \eqref{eq:tomography} and \eqref{eq:complete}, and \eqref{eq:btzcalib} returns the complexities from them. The partitions in turn fix the pair graph and the collective mergers through \eqref{eq:split}, and M\"obius inversion of \eqref{eq:inversion} and \eqref{eq:horizonmoebius} fixes the collective and horizon coefficients, with the inverse steps provided in the End Matter. Thus
\begin{equation}
 \{\widehat\cC_R\}\Longleftrightarrow\{(\Pi_R,\widehat w_R)\}
 \Longleftrightarrow(G,\{\beta_{R}\},\{\eta_{R}\}_{|R|\ge2}).
 \label{eq:chain}
\end{equation}
Every contribution to a correlator of order at least two is therefore separately reconstructible. The flags $w_R$ themselves may also require the singleton flags, which the uncalibrated complexities provide in the subtraction convention of \eqref{eq:btzmaster}, where the finite part of a singleton is fixed by the Gauss-Bonnet theorem (End Matter). No such input is required when all singleton wedges are disks, since then $w_R=\widehat w_R$. 

Phase boundaries, where distinct candidates tie, can be included by a convention. The minimal homology regions of a subset are closed under intersection and union, so a unique innermost one exists, and selecting it for every subset preserves nesting and component minimality (End Matter). The reconstruction in \eqref{eq:tomography} and \eqref{eq:complete} then holds at every endpoint configuration of a given geometry, with each complexity taking the minimum value among its tied candidates.

\textcolor{mGreen}{\textit{Conclusions and discussion.}}---In holography, the emergence of spacetime is linked to the organization of quantum information in the boundary theory. We have demonstrated that holographic subregion complexity can reveal this organization in three-dimensional AdS space and static black hole geometry. Taken together, the renormalized complexities of all combinations of boundary subsystems determine which subsystems share a connected bulk region and whether it encloses a horizon. Remarkably, a connected bulk region may become accessible only when arbitrarily many subsystems are combined, although no smaller collection connects even two of them. Our results reveal a role for complexity beyond quantifying geometric size as identifying how access to bulk information is distributed across the boundary. Whether this geometric organization is reflected in the microscopic cost of preparing quantum states in the boundary theory  \cite{Abt:2017pmf,Gerbershagen:2024qlz,Leutheusser:2025zvp}  remains an important question. Beyond leading order in $c$, enhanced corrections turn an RT phase transition into a crossover \cite{Marolf:2020vsi,Dong:2020iod}, and the wedge is refined into max- and min-entanglement wedges \cite{Akers:2020pmf,Akers:2023fqr}. How the quantized complexity plateaus join there is also an open question.

\textcolor{mGreen}{\textit{Acknowledgments.}}---
This work was supported by the National Natural Science Foundation of China (Grant Nos. 12365010, 12564049, 12365014), the Jiangxi Provincial Natural Science Foundation (Grant No. 20242BAB26009), and the Natural Sciences and Engineering Research Council of Canada. J.Y. acknowledges support from the Natural Sciences and Engineering Research Council of Canada through a Canada Graduate Research Scholarship-Doctoral [Funding Reference Number: $110\_2026\_2027\_$Q$1\_571$]. Research at Perimeter Institute is supported in part by the Government of Canada through the Department of Innovation, Science, and Economic Development and by the Province of Ontario through the Ministry of Colleges and Universities.

\onecolumngrid
\clearpage
\twocolumngrid
\section*{End Matter}
\raggedbottom
\emph{Topological finite part.}
For pure AdS$_3$ spacetime,  let $K=-L^{-2}$ be the Gaussian curvature, $\kappa_g$ the geodesic curvature of the cutoff boundary $z=\eps$, $d\lambda$ its proper length element, and $\vartheta_\alpha$ the exterior turning angle at corner $\alpha$, the Gauss-Bonnet theorem yields
\begin{equation}
 -\frac{\Vol(\Sigma_R)}{L^2}
 +\int_{\partial\Sigma_R\,\mathrm{cutoff}}\kappa_g\,d\lambda
 +\sum_{\alpha=1}^{2|R|}\vartheta_\alpha=2\pi\chi_R.
 \label{eq:gb}
\end{equation}
RT arcs contribute no geodesic curvature. In the vacuum the cutoff integral is $|A_R|/\eps+O(\eps/\rho_{\min})$, where $|A_R|$ is the total interval length and $\rho_{\min}$ the minimum radius of an RT arc, and the corner sum approaches $\pi |R|$. The finite area is thus $\pi L^2(|R|-2\chi_R)$ and  dividing by $8\pi L\GN$ gives \eqref{eq:master}. Each component is a disk in the simply connected vacuum slice. The same argument applies to smooth constant curvature black hole slices, but their components can also be annuli.

\emph{Component minimality.}
We work away from RT ties for every nonempty subset, with the same endpoint cutoff throughout. Let $K_a$ be a component of $\Sigma_R$, $U_a$ be its boundary label set, and $s_a$ be the length of its RT boundary divided by $4\GN$, including the horizon when present. Each $K_a$ is an admissible homology region for $A_{U_a}$, so its RT entropy satisfies $S(A_{U_a})\le s_a$. Subadditivity and componentwise additivity give \cite{Headrick:2007km}
\begin{equation}
 S(A_R)\le\sum_a S(A_{U_a})\le\sum_a s_a=S(A_R)
 \label{eq:em_component_minimality}
\end{equation}
and every inequality is saturated. Thus each component minimizes the RT length for its own labels, and uniqueness identifies it with $\Sigma_{U_a}$, including its disk or annular topology. The endpoint divergences match separately, so this argument survives cutoff removal. Conversely, nesting places any connected $\Sigma_{U}$, with $U\subseteq R$, inside one component of $\Sigma_R$ \cite{Wall:2012uf}. Its maximal connected label subsets are therefore exactly the blocks of $\Pi_R$.

\emph{Graph resummation.}
For $n\ge2$, the alternating sum of $|U|$ vanishes, so the graph contribution is minus the alternating sum of $k(G[U])$. A fixed nonempty connected vertex set $S$ is a component of $G[U]$ exactly when $U=S\cup V$ with $V\subseteq[n]\setminus N_G[S]$. Its contribution is $-(-1)^{n-|S|}\sum_{V}(-1)^{|V|}$. The inner sum is zero unless $N_G[S]=[n]$, when it is one. Summing the surviving connected dominating sets establishes \eqref{eq:graphterm} for every pair graph, including its parity sign, in agreement with  \cite{Caputi:2023cdp} for connected $G$.

\emph{The separation window.}
Set the common interval length to one and the common separation to $r$. For a block $U$ of $m$ chosen intervals, let $g_j$ be the dimensionless gap between its $j$th and $(j+1)$th members. Omitted intervals are included in this span, so $g_j\ge r$. Let $u_a,v_a$ be the left and right endpoints of interval $a$. For ordered block members $a_1<\cdots<a_m$, its matching has outer arc $(u_{a_1},v_{a_m})$ and gap arcs $(v_{a_j},u_{a_{j+1}})$. Distinct blocks form a noncrossing partition, so their hulls are disjoint or one lies within a gap of the other. Conversely, a matching determines its wedge components. This is a bijection between noncrossing matchings and noncrossing partitions. Exponentiating the additive RT score therefore gives, with $\Pi_P$ the partition associated with candidate $P$,
\begin{equation}
 e^{\mathfrak s_P}=\prod_{U\in\Pi_P}F_{U},
 \quad
 F_{U}=\Bigl(|U|+\sum_{j}g_j\Bigr)\prod_{j}g_j,
 \label{eq:em_factor}
\end{equation}
where $j=1,\ldots,|U|-1$ runs over the gap spans $g_j$ of $U$. A singleton has $F_{U}=1$. For $m\ge2$, this expression increases in each gap, so $F_{U}\ge f_{m}(r)=[m+(m-1)r]r^{m-1}$, with equality for consecutive members. The function $f_{m}$ increases from $0$ to $2m-1$ on $0<r<1$, yielding a unique root $r_{m}$ of $f_{m}(r_{m})=1$.

The thresholds are ordered. The condition on the ratio can be expressed as
\begin{equation}
 \begin{aligned}
 \frac{f_{m+1}(r)}{f_{m}(r)}
 &=\frac{r(m+1+mr)}{m+(m-1)r}<1\\
 &\Longleftrightarrow r<\rho_{m}=\sqrt{1+m^{-2}}-m^{-1},
 \end{aligned}
 \label{eq:em_ratio}
\end{equation}
with $\rho_{m}$ the separation where the ratio equals one, and $\rho_{m}>1-1/m$. For $m\ge3$,
$
 f_{m}(1-1/m)
 =(2m-2+1/m)(1-1/m)^{m-1}
 >(2m-2)/e>1,
$
since $(1-1/m)^{m-1}>e^{-1}$. For $m=2$, $f_2(1/2)=5/4>1$. Therefore $r_m<1-1/m<\rho_m$, and \eqref{eq:em_ratio} gives $f_{m+1}(r_m)<1$, hence $r_{m+1}>r_m$.

For $r_{n-1}<r<r_n$, every nonsingleton block in a proper subset has $2\le m\le n-1$ and thus $F_{U}\ge f_{m}(r)>1$. All such matchings lose to the discrete partition, whose exponentiated score is $1$. For the full set, its shell with one block has score $f_n(r)<1$, whereas every other partition has score at least $1$ by the same argument. So every proper subset is discrete while the full wedge is connected. The pair graph is empty, $\cG_R=0$ on proper subsets, and $\cG_{[n]}=n-1$. M\"obius inversion then gives $\beta_{R}=(n-1)\delta_{R,[n]}$ and the correlator in \eqref{eq:windowvalue}.

\emph{BTZ topology and complete two-interval competition.}
The static exterior is an annulus. A minimizing RT surface has disjoint simple boundary geodesics and can include the horizon once. A boundary geodesic with angular span greater than $2\pi$ intersects one of its quotient images and cannot minimize, because exchanging the intersecting segments shortens the surface. Every boundary-attached component cut off by simple arcs is a disk. The remaining component, if present in the homology region, is annular and unique, so $\chi_R=k_R-w_R$. The RT candidates of $A_R$ are the noncrossing matchings of its $2|R|$ endpoints, each combined with the face of the chord diagram that contains the horizon, $\binom{2|R|}{|R|}$ in total. Every arc is the geodesic homotopic to the boundary arc on the side of its chord away from the horizon, and the horizon is added when its face lies in the homology region. This enumeration gives the six candidates below and the twenty of \eqref{eq:inverse_example}. The horizon itself has vanishing geodesic curvature. The cutoff at $\rho=\rho_c$ contributes the volume divergence $\rho_c|A_R|$, with $|A_R|$ now the total angular length and no finite remainder, and $2|R|$ corner angles tending to $\pi/2$, which gives \eqref{eq:btzmaster}. Subtracting singleton complexities gives \eqref{eq:btzcalib} and their additive contributions cancel from every correlator with $|R|\ge2$, establishing \eqref{eq:horizonmoebius}.

For an angular geodesic span $\theta$, define the dimensionless geodesic score \cite{Hubeny:2013gta,Maxfield:2014kra}
\begin{equation}
 q_h(\theta)=2\log\sinh(h\theta/2),\quad 0<\theta<2\pi.
 \label{eq:btzscore}
\end{equation}
The physical length is $Lq_h$ plus the same endpoint regulator term for every arc, and a horizon contributes $2\pi Lh$. For interval lengths $a,b$ and gap lengths $g,d$ satisfying $a+b+g+d=2\pi$, let $D$ denote the disconnected candidate, $C_g$ and $C_d$ the disks connected across the respective gaps, and $H$ the annular union. The candidates $H_1$ and $H_2$ have one annular singleton and a separate disk for the other interval. The six candidate scores individually are
\begin{equation}
 \begin{aligned}
 D&=q_h(a){}+q_h(b),\,
 C_g=q_h(g)+q_h(a+b+g),\\
 C_d&=q_h(d)+q_h(a+b+d),\,
 H=q_h(g)+q_h(d)+2\pi h,\\
 H_1&=q_h(b)+q_h(2\pi-a)+2\pi h,\\
 H_2&=q_h(a)+q_h(2\pi-b)+2\pi h.
 \end{aligned}
 \label{eq:twoscores}
\end{equation}
In terms of the component number and horizon flag $(k_{12},w_{12})$, the candidates $D$, $C_g$, $C_d$, and $H$ give $(2,0)$, $(1,0)$, $(1,0)$, and $(1,1)$, whereas $H_1$ and $H_2$ give $(2,1)$. For the equal intervals $a=b<\pi$ in Fig. \ref{fig:btz}, the final two are longer than $D$, since $a<\pi$ and $q_h$ increases. Thus the four remaining candidates give the complete RT competition \cite{Ben-Ami:2014gsa}. For thermal AdS space replace $q_h(\theta)$ by $q_{\mathrm{vac}}(\theta)=2\log\sin(\theta/2)$, where the subscript denotes the vacuum disk rather than the zero-temperature limit of BTZ. The disk has only the direct and connected endpoint matchings, with scores $q_{\mathrm{vac}}(a){}+q_{\mathrm{vac}}(b)$ and $q_{\mathrm{vac}}(g)+q_{\mathrm{vac}}(d)$.

At $g=0.5$, thermal AdS space favors the connected matching by $0.248L$ for $a=1.1$ and by $5.14L$ for $a=2.6$. At $h=1$, BTZ favors $D$ by $0.614L$ in the first case and $H$ by $0.460L$ in the second. These strict gaps establish the changes of $(B_{12},w_{12})$ across $h=1$ reported in the main text and their stability. For the second case the later crossings satisfy
\begin{equation}
 q_h(2\pi-d)-q_h(d)=2\pi h,\,
 2q_h(a)=q_h(g)+q_h(2a+g),
 \label{eq:btzcrossings}
\end{equation}
with the other candidates subdominant at each root.

\emph{Singleton calibration.}
An annular singleton wedge is constrained. An interval of angular length $a$ compares the scores $q_h(a)$ and $q_h(2\pi-a)+2\pi h$, using \eqref{eq:btzscore}. Since $q_h$ increases, an annular singleton must have $a>\pi$. Disjoint intervals permit at most one such singleton. Its complementary interval has length below $\pi$ and a disk wedge. Every subset excluding its label $i$ lies in that complement. Nesting therefore precludes a horizon cycle. Subsets containing $i$ retain the singleton's cycle. Consequently, 
$w_{\{i\}}=1\quad\Longrightarrow\quad w_R=\mathbf1[i\in R],\quad \widehat w_R=0.$

\emph{Reconstruction.}
With component minimality and nesting established above,\eqref{eq:tomography} and \eqref{eq:complete} hold in both singleton cases and need no prior knowledge of the singleton flags. Pair values determine $G$, \eqref{eq:split} then fixes $\cG_R=B_R-t_R$, and M\"obius inversion recovers its full coefficient family. For orders at least two, the horizon coefficients of $w$ and $\widehat w$ coincide because their difference is singleton additive. All three sectors are therefore reconstructed separately. Conversely, $G$ and $\{\beta_{R}\}$ give $B_R=t_R+\sum_{\emptyset\ne U\subseteq R}\beta_{U}$, while $\widehat w_R=\sum_{U\subseteq R,\,|U|\ge2}\eta_{U}$ because $\widehat w_{\{i\}}=0$, so \eqref{eq:btzcalib} recovers the calibrated complexities.

\emph{Singleton horizon flags.}
In the fixed subtraction convention of \eqref{eq:btzmaster}, which removes only the divergence, the cutoff integral of \eqref{eq:gb} leaves no finite part, so $\cC_{\{i\},\mathrm{ren}}=-c/12+(c/6)\,w_{\{i\}}$ is unambiguous and $w_R=1$ when some nonempty $U\subseteq R$ satisfies $6\cC_{U,\mathrm{ren}}/c+|U|/2=|U|$. Then $B_R=6\cC_{R,\mathrm{ren}}/c+|R|/2-w_R$. Calibration can remove this information. At $h=1.2$, compare $([0,0.01],[3,3.01])$ with $([0,6],[6.13,6.14])$, in radians. Both have $\Pi_{12}=\{\{1\},\{2\}\}$ and every calibrated entry zero, but $(w_1,w_2,w_{12})$ is respectively $(0,0,0)$ and $(1,0,1)$. Direct RT comparisons using \eqref{eq:twoscores} give the disconnected disk and the annular singleton with a separate disk as minima, with length gaps approximately $23.9L$ and $1.81L$. Singleton complexities recover the missing flags through $w_{\{i\}}=6\cC_{\{i\},\mathrm{ren}}/c+1/2$.

\emph{Phase boundaries.}
Let $|\partial\Sigma|$ be the regulated length of the bulk boundary of a homology region, the horizon included. For homology regions $\Sigma$ of $A_R$ and $\Sigma'$ of $A_{R'}$ with $R\subseteq R'$, the regions $\Sigma\cap\Sigma'$ and $\Sigma\cup\Sigma'$ are homology regions of $A_R$ and $A_{R'}$, and $|\partial(\Sigma\cap\Sigma')|+|\partial(\Sigma\cup\Sigma')|\le|\partial\Sigma|+|\partial\Sigma'|$. For $R=R'$ this closes the minimal regions of $A_R$ under intersection and union, and we take their common intersection as $\Sigma_R$ when candidates tie. For $R\subseteq R'$ it makes $\Sigma_R\cap\Sigma_{R'}$ minimal for $A_R$, so $\Sigma_R\subseteq\Sigma_{R'}$. In \eqref{eq:em_component_minimality} each $K_a$ is minimal for $A_{U_a}$ and contains $\Sigma_{U_a}$; were they different, replacing $K_a$ by $\Sigma_{U_a}$ would give a minimal region strictly inside $\Sigma_R$. Nesting and $K_a=\Sigma_{U_a}$ thus hold without uniqueness, and the arguments above apply unchanged. A larger minimal region has no more components and keeps any annulus, so the innermost one gives the lowest complexity among the tied candidates.

\end{document}